\documentclass[prx,aps,reprint,a4paper,superscriptaddress,citeautoscript,floatfix]{revtex4-2}
\usepackage{amsmath,amsfonts,amssymb}
\usepackage{newtxtext,newtxmath}

\usepackage[pdftex]{graphicx}
\usepackage{microtype}
\usepackage[svgnames]{xcolor}
\usepackage[colorlinks=True,linkcolor=DarkRed,citecolor=ForestGreen,urlcolor=MediumBlue,
	pdfstartview=FitH,bookmarks=False,pdfpagemode=UseNone]{hyperref}

\usepackage{bm}
\usepackage{color}
\usepackage{quoting}
\quotingsetup{font=small}

\def\<{\langle}
\def\>{\rangle}

\begin{document}
\title{Survival Kit for a (Young) Theoretical Physicist in the Age of AI}

\author{Giulia Venditti}
\email{giulia.venditti@unige.ch}
\affiliation{Department of Quantum Matter Physics, University of Geneva, 24 quai Ernest-Ansermet, 1211 Geneva, Switzerland}
\affiliation{Geneva Quantum Center, University of Geneva, 1211 Geneva, Switzerland}

\author{Louk Rademaker}
\email{louk.rademaker@unige.ch}
\affiliation{Department of Quantum Matter Physics, University of Geneva, 24 quai Ernest-Ansermet, 1211 Geneva, Switzerland}
\affiliation{Geneva Quantum Center, University of Geneva, 1211 Geneva, Switzerland}
\affiliation{Lorentz Institute for Theoretical Physics, Leiden University, PO Box 9506, 2300 Leiden, The Netherlands}

\date{\today}

\begin{abstract}
With the advent of very successful AI models, many theoretical physicists are worried about their future. What would be the role of a human if everything can be done better by an AI?
This paper is a perspective to
interrogate ourselves and the scientific community about the future of theoretical physics. 
We strongly believe that, with a collective effort of the community, we can make the best use of AI and go back to a romantic era where conceptual understanding and creativity are at the core of our job.
This more philosophical viewpoint is complemented by a practical list of dos and don'ts for good scientific conduct with AI. 
We conclude with a call to the theoretical physics community to let the power of AI increase the quality and depth of our work, and not the quantity of published papers. 
\end{abstract}

\maketitle

Recently, quantum scientist Scott Aaronson~\cite{aaronson2026wonders} summarized his view on the quick development of AI as:
\begin{quoting}
    AAAAAAAAAAAAAAAAAAAAAAAAAAA
\end{quoting}
He is far from being the only one who is stressed and panicking about the rise of AI in 2026. While the field of mathematics is particularly uprooted -- with as biggest shock the claimed  AI-generated solution to the Navier-Stokes equations~\cite{openai2026navierstokes} and the claimed proof of the Riemann hypothesis~\cite{alpoge2026riemann,riemann2026nature} -- many in our field of theoretical physics are worried that soon there will either be no problems left for us to study and we will be all replaced by machines. Or, at the very best, our daily lives will be reduced to prompt engineering and checking AI-generated output, making the work of a theoretical physicist really boring. 
From a student's perspective, AI can also rob them of that frustrating but essential part of the learning process that deals with several trials and failures, which are essential to building intuition.

Indeed, there is no reason to suspect AI will not radically change theoretical physics. In our field of quantum matter physics, it will be a matter of time before some AI model predicts the next high-temperature superconductor, finds a new exactly solvable model with topological order --- ironically, while we typed, claims of exact FCI~\cite{Zhao.2026} and CSL models~\cite{Shen.2026} appeared on the arXiv, both clearly developed with AI ---, or ``solves" the Hubbard model.

We understand and partially share legitimate worry when students and colleagues alike feel depressed about our field's future. 
However, we do not believe that science in the future will or should be reduced to a mindless slavery of AI-generated output. 
{The best way to avoid or minimize such risk is, however, to join forces as a community. }

This paper serves as a manifesto of what theoretical physics is -- and always has been -- about. In the Age of AI we just entered, it is perhaps more important than ever to keep clear in mind what the goal is.
This is, to be repeated in different wordings throughout this paper,
\begin{quoting}
\textbf{to generate conceptual human understanding}.    
\end{quoting}

Keeping this in mind, we want to propose good practices for the use of and interactions with AI. At the same time, we want to interrogate our community (and ourselves) about the future of theoretical physics.
This means that we should ask ourselves what ``human understanding'' means {\em to us}, compared to the ``learning'' of large language models (LLMs). 
Although it is very difficult to give a sharp definition, we believe there is a conceptual difference between those.
AIs have been described as {\em stochastic parrots} \cite{bender2021parrots}, whereas we emphasize human {\em critical thinking}.
To put it in a simple way, AI's way of ``learning'' is based on stochastic systems, finding complicated patterns by minimizing some loss function, often defined in terms of probability distributions. 
And it needs a very large amount of data to ``learn''.
Humans do not need so much information to build intuition. 
We rely on inductive and intuitive thinking way more than we like to admit, before using our deductive skills.  
This is reflected in the well-known practice that we do not consider a student brilliant if they just learned by heart every piece of information in a book. Instead, critical reflection of the true meaning of some physical theory, rather than explicit results, are at the heart of science.  In Sec.~\ref{Sec:Understanding}, we explore the philosophical and historical ramifications of what human understanding is about.

Based on this framework, we provide an overview of what AI can do (Sec.~\ref{Sec:WhatCanAIdo}), and dos and don'ts on how to use AI (Sec.~\ref{Sec:DosAndDonts}) in our field. These sections aim to convince young students that the future of theoretical physics is more exciting than ever: thanks to advanced AI's we are more powerful than ever, \textit{and} we could go back to a romantic era where \textit{ideas} and \textit{concepts} are at the core of scientific work. 
This will hopefully help young researcher place AI correctly in their research, maximizing their creativity and comprehension of interesting physical phenomena in our universe.

We briefly discuss the ramifications of our views for education (Sec.~\ref{sec:education}), in other sibling fields, such as math, experimental physics, and engineering (Sec.~\ref{Sec:Siblings}), and for career planning (Sec.~\ref{Sec:Career}), hoping to stimulate the community.

Finally, to realize such a concept- and idea-driven academic environment requires a scientific community that supports this over quantitative paper production. We therefore end our paper with a call to our community in Sec.~\ref{Sec:Call}.


\section{The Goal of Science: Human Understanding}
\label{Sec:Understanding}

Why do we do science?

Answering this simple question will reveal us the path towards knowing \textit{how} to do science, including how to incorporate a sane and responsible use of AI tools. 

A first glimpse at an answer comes from the realization that the actual \textit{results} of a scientific endeavor -- publications,  factual knowledge or even technological applications -- are not necessarily the reason \textit{why} we do it. 

In fact, it is the natural human curiosity that spurs scientists to do science.
We want to understand how the world works, and it's genuinely fun, and we derive pleasure from the work of getting to the bottom of some phenomenon. For us, the key goal of science is, therefore, to gain \textbf{\textit{understanding}}. 

The focus on understanding implies that the facts themselves are not necessarily relevant. 
Nature and the universe constantly provide us with facts (grass is green, the sun rises), but knowing them is only the start. Understanding is an \textit{ability}, a \textit{skill}, that allows you to work with and process those facts. When you understand a phenomenon, you also can grasp causal relations that lie at the root of it. You have a mental model that allows you to generalize, predict new facts, and provide context.

The importance of understanding, rather than facts or results, is very clear when looking at some historical examples. Maxwell provided a unified description of electromagnetism in 1865, but his work was famously not understood by many contemporaries. Moreover, it did not include a key piece, namely how the electromagnetic fields exert forces. Only in 1895 did Lorentz provide a full understanding of Maxwell's fields including writing down the Lorentz force law. In the process, he produced another piece of math -- the Lorentz transformations -- whose meaning was not really understood. It was Einstein, when he developed special relativity in 1905, who provided the understanding of these transformations by introducing the relativistic postulate \cite{einstein1989uber}. Throughout this history, facts preceded understanding, but the real scientific progress revolved around conceptual human understanding.

A similar history can be found in the development of quantum mechanics in the 1920s. It is worth mentioning that the founding figures of quantum mechanics, like Schrödinger, Heisenberg and Dirac, were not interested in applications or facts. Instead, they were primarily curiosity-driven. Ironically, most modern technological applications (including the semiconductor technology that allows for AI models) would not have been developed without some people in the '20s purely pursuing fundamental understanding for its own sake.

These historical examples inspired philosophers of science to formalize the role of understanding within science. According to De Regt, science revolves around understanding, where understanding  requires an \textit{intelligible} theory.\cite{deregt2017understanding,Regt.2024,Regt.2005,Krenn.2022} A theory is intelligible if it allows scientists to recognize qualitatively characteristic consequences of that theory without performing exact calculations. 
Such qualitative recognition is context-dependent, and person-dependent -- though not subjective. Understanding can be created and shared collectively, and only when understanding spreads among a full community can we say that a phenomenon is understood. 

In the context of AI, this implies that whether or not an LLM `understands' anything is irrelevant. It is only relevant whether us -- as human scientist, as part of a community of scientists -- understand the theory.

Going back to the origins of quantum mechanics, this role of qualitative understanding is very clear in the discovery of the electron spin. Early in 1925 Pauli published a set of quantum numbers that could reproduce atomic spectra. However, no-one really understood what those numbers meant. Goudsmit and Uhlenbeck, two students from Leiden, 
argued that one of these mysterious numbers from Pauli should be interpreted as the electron angular momentum -- a quantity that is classically forbidden~\cite{Uhlenbeck1925spin}. Their understanding contributed to the development of quantum mechanics, which was far more important than having a formula that precisely reproduced atomic spectra. 

Not all of us will produce similar groundbreaking theories. However, the principles of understanding also apply to modest scientific results. For example, last year we published a work (together with Christophe Berthod) on Majorana zero modes in superconducting vortex-core states~\cite{Venditti2026}. 
Initially, during our calculations it looked 
like reversing the vortex chirality made the Majorana mysteriously disappear.
Our task was to understand \textit{why} this Majorana seemingly disappeared, and contrary to the history of Ettore we managed to ``find'' the lost Majorana zero mode: it was just moved away from the vortex-core center, where we expected to find it. 
In the end, we spent way more time trying to understand the physical meaning of our calculations, rather than calculating the solution of that model itself. 

This is a blueprint for how theoretical physics research in the end boils down to human understanding. 
The actual ``solution" to some calculation does not matter; what matters is \textit{how we make sense of it}.

In all stories, \textit{understanding what a result means} is the true scientific progress, not the calculation itself.
Understanding, and by extension science itself, is therefore a context-dependent \textit{skill}, rather than a pile of calculations, proofs and facts. Mastering the skill of understanding is why we do science, and this skill is trained by discussing and sharing with fellow scientists. 
Once you truly understand a result, it allows you to build further with new questions and insights.
Whether it is a student and their PhD advisors, or Uhlenbeck and Goudsmit in the summer of 1925, the questions that are relevant to \textit{us humans}, and the answers that we get, are the result of discussions and talks where we share our sense of understanding (and misunderstanding). 

We would like to emphasize that, in effect, not much has changed in terms of the big goals of science. Human understanding was always at the center -- despite grant agencies and academia pushing for ``applications'' and a high $h$-index. As such, the academic atmosphere has been unhealthily focused on generating quantifiable results over deep understanding. This is a problem that existed before AI, and now becomes only more pressing. 
From our point of view, AI just made the distinction clearer between ruthless result-chasing, and pursuing deep, conceptual comprehension.


\section{What can AI do?}
\label{Sec:WhatCanAIdo}

The discussion so far has been quite philosophical, and only allusions have been made to how powerful AI is. Here, let's talk about what AI can actually do (at the end of 2026) in the field of theoretical physics.

\begin{itemize}
    \item AI is naturally good at \textbf{coding}. In fact, that was the original use of models like ChatGPT and Claude: they can debug, improve algorithmic efficiency, translate between programming languages, incorporate and apply existing software packages. It can also write code from scratch (`vibe coding'): just give it a task, and it will generate code -- even if you do not understand what the algorithm should look like.
    
    \item AI models can \textbf{solve well-defined problems} without any difficulties. In fact, any undergraduate or graduate textbook exercise or even exam questions can be correctly solved. The coding part allows for any solution that requires a numerical approach; within the last year or so, it can also provide analytical derivation and spell out logical arguments. That last part has been instrumental in the improvements in the field of math, see Section~\ref{Sec:Siblings}.
    
    \item As LLMs (large language models), the recent AI models are naturally trained to \textbf{write text}. As such, it is good in correcting spelling and grammar, also in helping how to phrase certain sentences. It can also write longer pieces of text and try to structure them, but often the results are not really easy to read or comprehend by humans. 
    
    \item A natural follow-up on the writing part is the AI's ability to \textbf{read literature}. It can now easily (and mostly correctly) summarize books and scientific articles. It can perform an independent literature search, and provide a BibTeX file of relevant references. 
    
    \item AI can also be used to \textbf{make images}. This includes artistic renderings of an idea, technical drawings, but also scientific plots for in a publication, or presentation slides.
    Visualization of your work, through artistic renderings, technical drawings, or traditional graphs, can help you understand concepts. Often, we plot a function before we truly understand it; with AI we can do this much faster than before.
    Using AI is different than letting AI do it for you: there are plenty of artists that {\em use} AI for their creations, but the artist is still the one who has the idea. Here, AI is just the tool used instead of a brush~\cite{LasinodoroEd}.
    
    \item It can translate handwritten notes into other formats, such as \LaTeX, or make PowerPoint slides.
    
    \item Given the combined capacity of reading, writing, and problem-solving, an LLM is also a great companion to \textbf{interact} with. You can simply bounce an idea, do a quick calculation, or request critical feedback on any input you provide. This can help rephrase, clarify, and even present ideas in a clearer way.
    Their critical feedback, however, should never replace a good discussion with colleagues who criticize your work!    
\end{itemize}

For all these tasks there are different ways that you can execute them. On the one extreme you let AI do all the work: for example, you just ask it `find a new superconducting material' and then come back a few weeks later to see if it found any. This is the \textit{delegation} approach: no human work is required; all is left to the AI. 

Another possibility is to completely do your own research, and only use AI to criticize, explain, or correct your work afterwards. This is the \textit{comprehension} approach: at every step, the human is in charge and understands fully what is done. 

There is not (yet) much research on the pedagogical consequences of AI, but the few published studies strongly suggest that the delegation approach is hurting your own skills as a scientist~\cite{Messeri2024illusions,Bastani2025guardrails}. In a simple set-up, the participants were asked to solve a problem and were divided into groups with different approaches to AI use. Afterwards, their comprehension and skills are tested. 
Researchers at MIT found that \cite{kosmyna2025brain}
\begin{quoting}
    LLM users consistently underperformed at neural, linguistic, and behavioral levels.
\end{quoting}
A similar research performed at Anthropic \cite{shen2026skill} concluded that
\begin{quoting}
    AI use impairs conceptual understanding, code reading, and debugging abilities, without
    delivering significant efficiency gains.
\end{quoting}
In both cases, however, the path towards responsible and skill-enhancing AI use was also found: namely the approach where AI is used to increase our comprehension, rather than focusing on getting solutions. It is clear that the \textit{delegation approach is hurting science}.

\section{Dos and Don'ts}
\label{Sec:DosAndDonts}

Since the goal of science -- and in particular theoretical physics -- is to gain human understanding of the world around us, we argue that AI must be used as a powerful tool to \emph{support} our understanding. 
In that sense, AI is like any other tool that can speed up research, but in the end both input and output of such tool should be human-readable, human-written and human-understandable.

It also means that, since any computation is quickly done with the help of AI, the focus of the role of a theoretical physicist shifts to conceptual understanding and critical thinking, rather than technical mastery of some specific (numerical) codes or tools.
The interaction with an LLM can also help to advance skills and understanding, but it should be done wisely, as there is a high risk of becoming lazy and just delegate. That would avoid all the frustration that naturally comes with learning something new.
Someone might still use this offloading and make indiscriminate use of AI, as it is already happening. 
In our perspective, this won't benefit scientific development.
The philosophical viewpoint of Sec.~\ref{Sec:Understanding}, together with the capacities of AI mentioned in Sec.~\ref{Sec:WhatCanAIdo}, thus results in a concrete list of dos and don'ts when it comes to AI use.

\begin{enumerate}
    \item Decide for yourself what the \textbf{relevant questions} are. In other words: do not let your research program be determined by an AI. 
    This also means that you need to \textit{have a plan}: right now, any AI {`wants'} to keep you on the platform, adding many useless details that risk to make you lose time and lose focus. Do not let them. If you don't have a properly defined question, you risk losing more time interacting with the AI than if you just used pen and paper.
    
    \item \textbf{Publications should be} mostly \textbf{human-written}, because this is how you communicate your conceptual insights and understanding with other humans. You can use AI to make a result clearer, check consistency, to polish your (English) grammar and sentences, but most of the writing part should be done by humans.
    
    \item A paper should \textbf{focus on conceptual understanding}, not on some quick result. Think about which papers in our field you consider well-written, interesting, and relevant -- and aim to reach that level. 
    It also means that if you find some result or solution, describe in your paper why this result is applicable and interesting to a wider class of problems and people. You can also ask yourself the question: what does the answer to this problem teach me about physics, beyond this specific problem?
    
    \item As a corollary, papers should be \textbf{concise} and focused. We do not need more detailed papers, but rather papers that carry a \textit{deep} meaning.
    Great examples of well-written, concise papers are Anderson's More is Different~\cite{anderson1972more}  or Haldane's Chern insulator~\cite{Haldane}. 
    Note that concise doesn't necessarily mean `short'; it means that every sentence carries its own intellectual weight, as in Kitaev's honeycomb model paper~\cite{Kitaev2006}.

    \item More than ever, use your \textbf{critical thinking}. Don't believe anything that you cannot derive yourself. While we always advocate this approach, this especially applies to AI-generated results.
    
    \item You can use \textbf{AI for literature search}, but once it turns up a series of relevant references, read the references themselves. And check whether it didn't miss something: AI regularly misses important references, because what \textit{you} find important is not necessarily what the AI proposes to be important.
    
    \item AI can \textbf{help with coding}, but only to speed up coding and debugging. You should always know exactly what a code does, and understand the basic algorithmic principle (this point connects to education, see Section~\ref{sec:education}). 
    
    \item You can use \textbf{AI to discuss} and bounce off ideas, check derivations, numerics and consistency, make plots. But in the end, what you take from that is entirely up to you.
    
    \item \textbf{Disclose} in your papers how and how much you used AI. 
\end{enumerate}

This year, Parisi and Zamponi published a paper which provides an example of our viewpoint~\cite{Parisi2026}, including all the dos and don'ts we mentioned above. 
In their work they found an analytical proof for the scaling of the full replica symmetry breaking critical exponents. 
Their results were obtained through interactions with Claude, which they properly disclosed in the abstract. 
The result itself is, however, fully attributable to Parisi and Zamponi: they used an AI tool to answer a relevant question and develop a proof, which was understood and verified by themselves.
We think their approach is a way to make the best use of AI, expanding the knowledge without being a total waste of water and electricity.

We'd like to stress it once again: without human input and human-understandable output, there is no scientific progress.

\section{Education}
\label{sec:education}

We are not the only ones asking ourselves how the education system should adapt.
Our list of dos and don'ts for responsible AI use also applies to how to use AI in the context of education. Students should learn how to ask relevant questions, how to disseminate their ideas through writing or discussing, and they should develop critical thinking and conceptual understanding. 

As our mathematical friends already pointed out~\cite{tao2026blogmisalignment, tao2026math20, tao2026mathage,leiden2026declaration}, doing exercises with both known problems and open problems is a proxy to help us gain this skill-set. In traditional teaching, students are often asked to do homework exercises which are then subsequently graded to test their comprehension. Unfortunately, with the improvements of AIs, this is now pointless. 

To keep stimulating students to try to solve problems themselves, with minor or only responsible AI use, therefore requires hands-on and in-person education. As early as possible, students should be asked to work out solutions to problems in front of a blackboard with nothing else beside a piece of chalk. Ideally, this could be done in groups, with other students and the teacher actively engaging in discussions and questioning every step of the problem solving approach. 

At the same time, students can of course use AI to find resources and train themselves in greater detail than they could ever before. As long as, of course, the student realizes that the answer to a problem is not what they are looking for. 
At the same time, we should also not underestimate our students' willingness to learn and their awareness about indiscriminate use of AI.

Since for universities it is important to hand out degrees, the students need to be tested and graded.
For that, in-class closed-book no-computer paper-and-pencil exams or oral exams are the only way forward. Ironically, with the enormous advent of computer power, most of the teaching should become less reliant on technology! 

At the same time, courses of programming, algorithms, and numerical tools are now even more important.
As we suggest above, you should know the algorithm that you are using. And just like how we learn to do addition by hand before letting a computer do it, we should practice with advanced algorithms before letting AI help us out. This way, students learn how to make an educated guess about what the result will look like and be able to validate the correctness of such a result. 
Of course, this includes specific ``AI-free" (virtual) environments where students can learn without being able to ask an AI to solve their problems.
Alongside, there should be separate classes on how to use AI -- just like we now have courses in ``Numerical Methods for Physics''.

\section{Our Siblings: Math, Experimental Physics, and Engineering}
\label{Sec:Siblings}

It seems that the math community is not only ahead of us in the applications of AI, but also in identifying how to incorporate AI in science. 
While we witness AIs allegedly solving Millennium problems --- the announced solution to the Navier-Stokes equations~\cite{openai2026navierstokes} and, while we write this essay, the Riemann hypothesis~\cite{alpoge2026riemann,riemann2026nature} ---
it is still worth noting that those questions were proposed by human beings throughout the centuries.

The importance of human understanding was already mentioned in the influential essay by Thurston in 1994 (!)\cite{thurston1994proof}, whose words can easily be applied to theoretical physics:
\begin{quoting}
    We are not trying to meet some abstract production quota of definitions, theorems and proofs.
    The measure of our success is whether what we do enables people to understand and think more clearly and effectively about mathematics (\textit{or physics}).
\end{quoting}
Similarly, Terence Tao gave a recent talk at Caltech on how math research should be done in the age of AI~\cite{tao2026math20}. His words can equally be applied to physics: the number of math (\textit{physics}) problems is infinite, and the difficulty level of such problems is unbounded. We could, in principle, turn on a big computer and ask it to generate non-stop ``solutions" to open problems. 
However, if no one understands them -- or worse, if no one even reads them -- then it is just a colossal waste of time and resources~\cite{UN-datacenters}. 
We work on physics problems not to solve them, but to learn and gain understanding \textit{while} solving them. As Tao said:
\begin{quoting}
    Problem solving is only a proxy for more valuable long-term goals. Open problems serve as “lighthouses”: not destinations to be reached in and of themselves, but as useful guides to explore the mathematical (\textit{or physics}) landscape.
\end{quoting}
These words are also echoed in a recent statement by 28 Fields Medalists on AI in mathematics \cite{fieldsmedalists2026misalignment}:
\begin{quoting}
    Solving problems is only a tool and proxy for achieving the primary goal of conceptual understanding and insight.
\end{quoting}

The reason why math has been more affected by AI than theoretical physics is likely because of its very rigorous nature. 
In math, every problem is a very well-defined problem. 
Instead, the intrinsic ``sloppiness'' of theoretical physics is tied to its close relationship with the experiments and observations of the real world.
We are aiming to provide qualitative connections between different observables, which is by definition not rigorous. 

Interactions with experimental physicists are therefore at the core of the work of theoretical physics. 
From their perspective, though, there is a question whether experimentalists \textit{need} theorists. 
Already now, there are easy software packages available to compute and simulate physical systems without the need of a theorist -- for example, to calculate a band structure using DFT \cite{giannozzi2009quantum}.
Yet, here again the role of understanding-as-a-skill pops up: 
Understanding theories is a skill, and that is something that theorists should train. Experimentalists will still value the skill to see whether models make sense, and to understand the physical meaning of their data. 
At the same time, theorists can still propose their predictions in specific setups, keeping experiments and theory in a positive feedback loop.
At the core of these interactions, there is always the quest for finding new interesting questions, rather than solving problems.

We also wish to add a side note
concerning the field of engineering. 
There is of course no sharp boundary between physics and engineering, but there is a philosophical difference between their approaches. To put it extremely: engineering doesn't care much about understanding, it only wants the thing to work. This is different with respect to the human understanding we have been emphasizing before.
Take as a concrete example the high-temperature superconducting cuprates. We do not know why they are superconducting, and this conceptual question has driven much condensed matter research for more than 40 years. From the engineering perspective, however, knowing the origin of superconductivity in the cuprates is not that important
if you want to build a levitating train out of it. 
In the (near) future, some AI model will likely predict materials with great superconducting capabilities. And even if no human on Earth understands why the model predicted that specific material, it is still a relevant engineering contribution. 
In short: 
understanding can happen without applications, and applications can happen without understanding. 

Despite this difference, both application-driven engineering and curiosity-driven science share one thing in common: in both cases, deciding what is worth the effort is a genuinely human concern!
In that sense, we're very much looking forward to seeing AI contribute to amazing new technologies -- and at the same time, giving us a lot of new opportunities to understand interesting phenomena.

\section{Hiring \& Career prospects}
\label{Sec:Career}

One of the worries that we hear from junior theoretical physicists is about their future careers. How will their contributions be judged in a world where AI can do much of their work?

As we wrote above, we believe that scientists should teach and pursue critical thinking, and
good research starts with a good question.
Similarly, our educational targets should not be many diplomas with high grades but the development of a new generation of critical thinkers.
Therefore, when hiring new theoretical physics students, senior scientists should not focus on sophisticated analytical, mathematical, and coding skills, but rather on their deep understanding of important concepts, creativity, and ideas.

This means that the work of a young scientist should be judged on whether it generates truly new insights, rather than quick solutions to problems.
Often we are judged on questionable but quantifiable outcomes such as our `$h$'-index or the number of publications written \cite{Hicks2015leiden}. 
Naturally, AI allows to maximize the number of papers to publish, as is already happening. But would that add something to the shared knowledge -- especially if no human reads them?
Luckily, arXiv already instituted a maximum on the number of papers that can be uploaded per month \cite{arxiv2026ratelimit}.
This is an important task for hiring and grant committees to focus on quality over quantity  \cite{Hicks2015leiden}. 

Moreover, in the last decades, we have been witnessing a tendency to provide intricate theories to interpret new experimental results. 
Igor Mazin called this the {\em inverse Occam's razor}~\cite{mazin2022inverse}, also pointing out that we should go back to preferring to publish experimental results with no definitive understanding -- provided that, of course, possible explanations are considered, discussed, and then excluded -- rather than having a quick and utterly complicated theory to make sense of the data.
All of this pins back to our romantic vision of science as a deep human understanding of the world, which clashes with the crawling idea that science is production, and a scientist's work is just to write a lot of papers.
In this regard, we believe that AI should not be used to improve efficiency in the sense of {\em producing} more results. 
On the contrary, it should and {\em can} serve the purpose of {\em giving scientists more time to think}~\cite{timetothink2024} -- and consequently seek to develop those skills and hire those that excell in understanding and comprehension.

\section{In Conclusion: A Call to our Community}
\label{Sec:Call}

This paper is a manifesto on how the future of academia should look, when new AI tools are widely available.

The human-driven need for understanding that is at the heart of scientific progress requires responsible AI use.
This can be done without deteriorating our skills as critical thinkers.
Instead, we can use AI to improve our power to find conceptual understanding.
The capabilities of AI are not static; they are evolving. 
If we want for AI to evolve to support our understanding, we need these to be trained to this scope, accounting for the proper credits of the discovery.

The recent solutions of Navier-Stokes and Riemann problems published respectively by OpenAI and Anthropic also pose the issue of the credits of such ``discoveries''~\cite{Castelvecchi2026}, and question the 
tools used to train their LLMs, particularly whether they learnt information from human mathematicians.
Properly training your AI with the approaches discussed above is therefore part of making it a useful tool.
One example of this, is the recently launched call by Giorgio Parisi and colleagues for a European Research Center of AI~\cite{Parisi2025-AI-manifesto},
\begin{quoting}
    to be conceived not as an industrial infrastructure but as a scientific and cultural initiative grounded in long-term vision, theoretical depth, and independence from corporate or political agendas' proposal to create an open-source public CERN-like world collab for AI.
\end{quoting}
If we manage to build and use AI tools to support our human understanding rather than supplementing it, we can really look forward to a golden age of science with unprecedented progress and new insights. 
Let us finally remember that AI misuse is not `free', and it comes at the cost of our own planet. The data centers built to sustain AI development have not only a `carbon footprint', but also a `water footprint' and a `land footprint'~\cite{UN-datacenters}.

With the collective effort of our community, we can really go back to a romantic era, where we search for new profound problems, instead of just solving $\epsilon$-corrections to the known ones. 
To conclude, let the AI debug our codes, while we think of ideas. Or, to paraphrase Joanna Maciejewska's meme
\cite{maciejewska2024laundry}:
\begin{quoting}
    AI should do our laundry, so we have time to do art.
\end{quoting}

\textit{Acknowledgements} --
Part of this perspective is the result of group discussions in Geneva and Leiden. 
We are grateful for discussions with Julian van der Kraats,
Catherine McCarthy,
Kabir Khanna,
Chengzhi Ye,
Johannes Motruk,
Wouter Bos,
Gautam Rai,
Dario Rossi,
Ivo Gabrovski,
Christophe Berthod,
Alessandro Marino,
José Dupont,
Anna Efimova, and
Yanis Wenger.
G.V. acknowledges important suggestions from Simone Trovato and Matteo Tortoli.
Disclaimer: no AI was used to write this paper. Claude was used to discuss and find references, which were accurately checked and selected and not blindly added.

\bibliography{references}
\end{document}